\documentclass[conference]{IEEEtran}
\IEEEoverridecommandlockouts

\usepackage{cite}
\usepackage{amsmath,amssymb,amsfonts}
\usepackage{graphicx}
\usepackage{textcomp}
\usepackage{xcolor}
\usepackage{booktabs}
\usepackage{multirow}
\usepackage{enumitem}
\usepackage{eso-pic} 

\begin{document}

\title{Joint CLR--ESR Dispatch of a Co-Located Data Center and
Battery Storage System in Electric Reliability Council of Texas}

\author{%
\IEEEauthorblockN{Viswamithra B}
\IEEEauthorblockA{\textit{Electrical and Electronics Engineering}\\
\textit{BITS Pilani, Hyderabad Campus}\\Hyderabad, India\\f20211076h@alumni.bits-pilani.ac.in}
\and
\IEEEauthorblockN{Pratyush Chakraborty}
\IEEEauthorblockA{\textit{Electrical and Electronics Engineering}\\
\textit{BITS Pilani, Hyderabad Campus}\\Hyderabad, India\\pchakraborty@hyderabad.bits-pilani.ac.in}
}

\maketitle

\AddToShipoutPictureFG*{%
  \put(\LenToUnit{\dimexpr(\paperwidth-\textwidth)/2\relax},\LenToUnit{14pt}){%
    \parbox[b]{\textwidth}{\scriptsize\noindent
      \rule{\textwidth}{0.4pt}\\[1pt]
      Accepted and presented at the 52nd Annual Conference of the IEEE
      Industrial Electronics Society (IECON 2026), Doha, Qatar,
      18--21 October 2026.\\
      \copyright~2026 IEEE. Personal use of this material is permitted.
      Permission from IEEE must be obtained for all other uses, in any
      current or future media, including reprinting/republishing this
      material for advertising or promotional purposes, creating new
      collective works, for resale or redistribution to servers or lists,
      or reuse of any copyrighted component of this work in other works.}}}

\begin{abstract}
We formulate a mixed-integer linear program (MILP) for joint
day-ahead dispatch of a hyperscale data center (DC) co-located
with a battery energy storage system (BESS) in the Electric
Reliability Council of Texas (ERCOT) market, jointly registered as
a Controllable Load Resource (CLR) and Energy Storage Resource
(ESR). The formulation encodes the post-RTC+B (Real-Time
Co-optimization plus Batteries) state-of-charge (SOC) duration
stacking constraint, requiring the battery to hold enough energy
in reserve to honor every committed ancillary service (AS) product
under simultaneous worst-case deployment. We validate on real
ERCOT day-ahead market (DAM) data spanning 364 pre-RTC+B and 226
post-RTC+B days. Two findings dominate. First, SOC duration
stacking produces a spontaneous BESS--CLR product specialization:
the battery concentrates on short-duration products while the data
center carries Non-Spinning Reserve, which the battery can offer
only in the narrow circumstance that its SOC sits at full charge
with no competing draw. Second, the optimizer absorbs the
post-RTC+B AS price collapse by routing capacity through the CLR,
so mean daily uplift, evaluated at zero CLR curtailment cost,
falls only modestly (3.9\%) across 590 real
market days, even as its composition shifts from AS revenue
toward grid cost reduction.
\end{abstract}


\section{Introduction}

Hyperscale data centers (DCs) are now one of the fastest-growing
classes of load seeking connection to the Electric Reliability
Council of Texas (ERCOT) grid. ERCOT was tracking more than
230~GW of large-load interconnection requests as of December
2025, mostly data centers~\cite{utilitydive2026}, with peak demand
expected to grow substantially. This growth occurs in an
energy-only market with no separate capacity revenue, so any DC
flexibility translates directly into ancillary service (AS)
capacity payments or avoided energy cost.

In parallel, utility-scale BESS deployment in Texas has expanded
rapidly, driven by the same energy-only revenue stack and
declining battery storage costs~\cite{comello2019}. On
December~5, 2025, ERCOT activated Real-Time Co-optimization plus
Batteries (RTC+B), replacing the legacy Operating Reserve Demand
Curve (ORDC) adder with an AS Demand Curve (ASDC) co-optimizing AS
with energy every five minutes via Security-Constrained Economic
Dispatch (SCED), and consolidating batteries into a single
bidirectional Energy Storage Resource (ESR)~\cite{ercot_rtcb2025}.
ERCOT projected over \$1~billion in annual wholesale
savings~\cite{ercot_rtcb2025}; the transition compressed AS
clearing prices substantially, with mean ECRS MCPC falling from
\$8.25/MWh to \$2.15/MWh in the data used here.

Co-locating a BESS with a DC at a shared Point of Interconnection
(POI) lets both jointly participate in energy and AS markets: the
DC as a CLR, the BESS as an ESR under the post-RTC+B single-model
framework. The portfolio extracts revenue from three streams no
single asset captures alone: AS capacity payments, energy
arbitrage, and reduced net grid import from CLR curtailment
scheduled into the day-ahead power balance.

\subsection{Related Work}

Prior work addresses adjacent problems but not this combination.
Shi et al.~\cite{shi2016} couple demand-charge management with PJM
regulation via a SOC box constraint predating RTC+B; Fu et
al.~\cite{fu2020} use IT and cooling control for frequency
regulation; Zhang et al.~\cite{zhang2025} dispatch surplus BESS and
thermal storage under progressive DC loading in Guangdong/CAISO, a
framing we adopt while extending to ERCOT's five-product AS stack
and post-RTC+B SOC enforcement. Xu et al.~\cite{xu2016} show
eligibility and SOC rules control realized storage revenue across
US ISOs, extended here to ERCOT; Iqbal and
Sarwat~\cite{iqbal2026} dispatch a behind-the-meter BESS via
risk-aware MILP outside the wholesale AS market. He et
al.~\cite{he2021} derive a marginal degradation-cost framework
informing our assumption (Section~\ref{sec:assumptions}). Sparks et
al.~\cite{sparks2025} evaluate microgrid sizing across US ISOs
without ERCOT-specific CLR mechanics; Shehabi et
al.~\cite{shehabi2024} report US DC demand at
$\sim$4.4\% of consumption in 2023, projected 6.7--12\% by 2028,
motivating our loading assumption.

No prior study models a co-located DC+BESS jointly registered as
CLR+ESR under ERCOT's post-RTC+B SOC enforcement; the CLR pathway,
five-product AS stack, and SOC duration stacking studied here are
absent from the literature.

\subsection{Contributions}

This paper makes three contributions:
\begin{enumerate}[itemsep=1pt,topsep=2pt]
  \item The first MILP for a DC+BESS jointly registered as
        CLR+ESR under ERCOT's post-RTC+B rules with explicit SOC
        duration stacking across five AS products.
  \item Empirical validation on 590 real ERCOT day-ahead market
        days demonstrating an emergent BESS--CLR product
        specialization that arises directly from the SOC
        stacking constraint and is absent from all prior
        formulations.
  \item Quantification of the structural impact of the December
        2025 RTC+B reform on optimal dispatch and revenue
        composition, showing that mean daily uplift falls only
        3.9\% in aggregate even though AS revenue falls by half,
        and a sensitivity analysis of the CLR curtailment-cost
        assumption underlying the grid-cost-saving channel.
\end{enumerate}

\section{Methodology}

\subsection{System Configuration}
\begin{figure}[t]
  \centering
  \includegraphics[width=0.85\columnwidth]{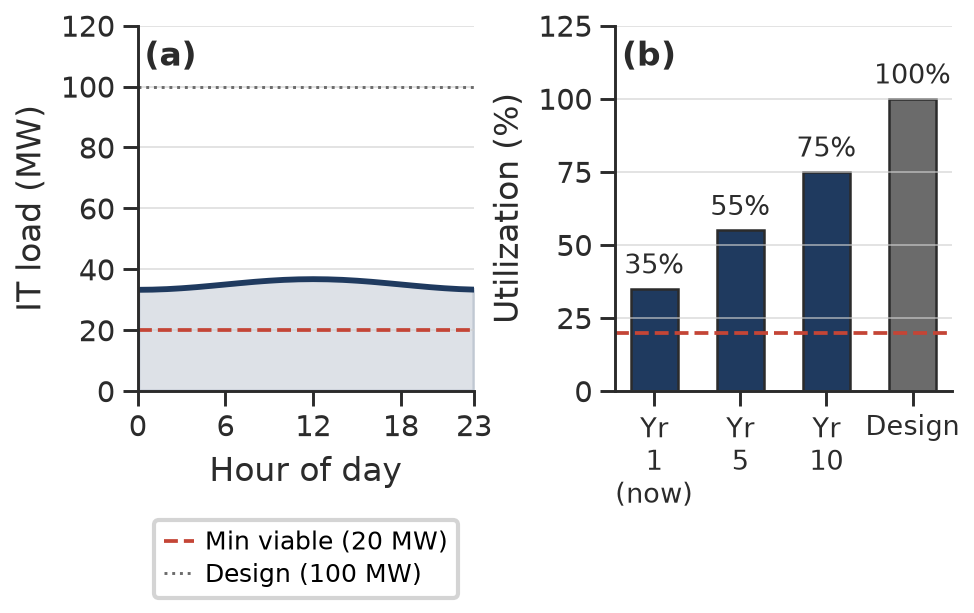}
  \caption{(a)~IT load profile at 35\% loading (33--37~MW),
  with the 20~MW Tier~III viability floor (dashed).
  (b)~Progressive loading trajectory: current utilization 35\%,
  with surplus electrical infrastructure available for grid
  service dispatch.}
  \label{fig:itload}
\end{figure}

The modeled facility is a 100~MW design-capacity DC and a
10~MW/30~MWh BESS sharing a 100~MW POI in ERCOT's North load zone
(HB\_NORTH). The DC operates at 35\% of design IT load, an
early-operational factor giving the CLR 15~MW of curtailment
headroom above the Tier~III minimum viable threshold of 20\%,
consistent with Zhang et al.'s~\cite{zhang2025} progressive-loading
concept and typical sub-50\% utilization at early-stage hyperscale
facilities (Fig.~\ref{fig:itload}); the remaining 65\% of
provisioned infrastructure (UPS, cooling, switchgear) is unused
and is what the CLR puts to market.

\subsection{Modeling Assumptions}
\label{sec:assumptions}
Three parameter groups here are author-set assumptions, not values
from a single source. \textit{BESS}: round-trip efficiency 90.25\%
($\eta^{ch}{=}\eta^{dis}{=}0.95$), 10~MW/30~MWh sizing, SOC range
3--28.5~MWh (10\%--95\%), and a \$5/MWh degradation proxy informed
by, but not identical to, He et al.'s~\cite{he2021} marginal
degradation-cost framework; similar applied studies report
\$6--15/MWh, so our figure sits just below published estimates.
\textit{CLR curtailment cost}: assumed \textbf{zero} in the main
results. No settled literature value exists for throttling DC
compute load: prior work models it as a nonlinear service-quality
penalty, not a flat rate, so we sweep it instead
(Section~\ref{sec:sensitivity}). \textit{AS deployment fractions}
($\bar{\beta}^{\text{ECRS}}{=}0.05$, $\bar{\beta}^{\text{Non-Spin}}{=}0.02$,
$\bar{\beta}^{\text{RRS}}{=}0.01$)
are likewise author-set assumptions. \textit{IT load}: a fixed synthetic 24-hour sinusoid,
$P^{IT}_t{=}35{+}1.75\sin(2\pi(t{-}6)/24)$~MW (35~MW mean,
$\pm$5\% amplitude), following Zhang et
al.'s~\cite{zhang2025} progressive-loading framing rather than
measured telemetry.

\subsection{ERCOT Ancillary Service Products}
\label{sec:as-products}

ERCOT procures five AS products, each cleared in its own auction
with its own hourly Market Clearing Price for Capacity
(MCPC). Table~\ref{tab:asproducts}
summarizes response time, sustain duration, and this facility's
modeled CLR participation. ERCOT's RTC+B rules do not categorically bar Controllable Load
Resources from Regulation or RRS: under NPRR1244, any CLR capable
of Primary Frequency Response must provide it, dispatched through
the same SCED channel used for generation and
storage~\cite{ercot_lr_training2025}. The restriction adopted here
is facility-specific: this DC's curtailment mechanism, a scheduled
day-ahead server throttling and batch-job deferral, is a coarse,
hour-granularity action, not the continuous, sub-second,
bidirectional modulation Regulation and RRS-PFR require. We
therefore restrict this facility's CLR offer to ECRS and Non-Spin,
whose deployment timescales (10~min, 30~min) match its achievable
control granularity.

\begin{table}[t]
\caption{ERCOT Ancillary Service Products and This Facility's
Modeled CLR Participation}
\label{tab:asproducts}
\centering
\small
\begin{tabular}{lccc}
\toprule
\textbf{Product} & \textbf{Response} & \textbf{Sustain} & \textbf{CLR modeled?} \\
\midrule
Reg-Up   & continuous & --      & no$^{*}$ \\
Reg-Dn   & continuous & --      & no$^{*}$ \\
RRS      & $\sim$10 s & 30 min  & no$^{*}$ \\
ECRS     & 10 min     & 60 min  & yes \\
Non-Spin & 30 min     & 4 h     & yes \\
\bottomrule
\end{tabular}
\vspace{2pt}

{\raggedright\scriptsize $^{*}$Excluded here due to this
facility's curtailment-only control granularity, not a categorical
ERCOT eligibility restriction on CLRs; a CLR with finer-grained,
continuously telemetered load control can qualify for these
products under NPRR1244.\par}
\end{table}

The BESS registers as an ESR under ERCOT's post-RTC+B
single-model framework, one bidirectional resource rather than
separate charge/discharge assets. The DC registers as a CLR,
exposing IT-load telemetry to ERCOT's SCED engine so curtailment
can be scheduled day-ahead. CLR curtailment is a scheduling
commitment, not a per-hour physical event: committing
$P^{CLR}_t$~MW for hour $t$ reduces scheduled net import and earns
the hourly MCPC regardless of deployment. Actual physical
curtailment (servers throttled, batch jobs deferred) occurs only
on deployment, an assumed $\sim$2\% of awarded Non-Spin hours
(Section~\ref{sec:assumptions}); the resulting grid-cost reduction
is a scheduling effect, not a claim that physical draw drops for
the full hour.

\subsection{Data}
\label{sec:data}

DAM energy settlement point prices and AS MCPCs are drawn from
public ERCOT settlement data via gridstatus.io, covering 364 of
366 calendar days in 2024 (leap year, the last complete calendar
year before RTC+B) and 226 of 227 days from 5~Dec 2025 to
19~Jul 2026. Two exclusions (10~Mar~2024, 8~Mar~2026) are Daylight
Saving Time days with only 23 local hours, incompatible with the
model's fixed 24-hour index; the third (31~Dec~2024) has no rows
in the source feed. Mean LMP rises \$27.10 to \$34.26/MWh pre- to
post-RTC+B; IT load and AS deployment factors are synthetic
(Section~\ref{sec:assumptions}). Both samples use their fullest
available extent rather than an equal truncated length, trading
symmetry for representativeness; Section~\ref{sec:regime} reports
a same-calendar-window check (Jan~1--Jul~19, 2024 vs.\ 2026) and a
size-matched bootstrap isolating the two-year gap from
sample-size mismatch. The post-RTC+B window excludes
August--September, ERCOT's highest-scarcity months, so this
remains the fullest evidence to date, not fully season-controlled.

\section{Day-Ahead Dispatch Optimization}

The MILP maximizes expected daily net revenue over a 24-hour
horizon, deciding energy dispatch, AS capacity offers, and CLR
curtailment at DAM clearing prices, the day-ahead market itself,
by design. RTC+B reformed the DAM directly, adding
AS Demand Curves to its procurement, so post-RTC+B DAM prices
already capture the reform's structural effect; real-time SCED's
five-minute co-optimization need not be replicated, since its
equilibrium is exactly what these DAM prices reflect. Indices:
hour $t \in \mathcal{T} = \{0,\ldots,23\}$ with $\Delta t = 1$~h;
AS product $s \in \mathcal{S} =
\{\text{Reg-Up, Reg-Dn, RRS, ECRS, Non-Spin}\}$.

\subsection{Objective Function}

\begin{align}
\max \sum_{t \in \mathcal{T}} \Bigl[\;
  &\underbrace{\textstyle\sum_{s} \lambda^s_t C^s_t}_{\text{AS capacity}}
 +\underbrace{\lambda^E_t(P^{dis}_t {-} P^{ch}_t)\Delta t}_{\text{arbitrage}}
 \nonumber\\
 &+\underbrace{\textstyle\sum_{s \in \mathcal{S}_{e}}
    \bar{\beta}^s \lambda^E_t C^{s,\text{B}}_t \Delta t}_{\text{deployment rev.}}
 \nonumber\\
 &-\underbrace{\lambda^E_t P^{POI}_t \Delta t}_{\text{grid cost}}
 -\underbrace{c^{deg}(P^{ch}_t{+}P^{dis}_t)\Delta t}_{\text{degrad.}}
 \nonumber\\
 &-\underbrace{c^{curtail} P^{CLR}_t \Delta t}_{\text{curtailment}}
\;\Bigr]
\label{eq:obj}
\end{align}

\noindent where $\lambda^E_t$~[\$/MWh] is the DAM energy LMP at
HB\_NORTH; $\lambda^s_t$~[\$/MW-h] is the DAM MCPC for product $s$;
$C^s_t = C^{s,\text{B}}_t + C^{s,\text{C}}_t$~[MW] splits the total
AS offer between BESS (B) and CLR (C); $\bar{\beta}^s$ is the
assumed AS deployment fraction (Section~\ref{sec:assumptions});
$c^{deg}$ and $c^{curtail}$ are the degradation and curtailment
cost proxies. The sixth term vanishes at baseline
$c^{curtail}{=}0$; without it, C1 and C6 guarantee $P^{CLR}_t$ is
always driven to its ceiling whenever $\lambda^E_t{>}0$, a corner
solution rather than a genuine tradeoff
(Section~\ref{sec:sensitivity}). The third term values expected
real-time settlement of AS that gets deployed, over
$\mathcal{S}_{e}{=}\{$RRS, ECRS, Non-Spin$\}\subset\mathcal{S}$,
excluding Reg-Up, whose symmetric deployment is treated separately
(C3).

\subsection{Power Balance and BESS Mode}

\textbf{C1 --- POI power balance:}
\begin{equation}
P^{POI}_t = P^{IT}_t - P^{CLR}_t + P^{ch}_t - P^{dis}_t
\quad \forall t
\label{eq:c1}
\end{equation}
\noindent where $P^{POI}_t$~[MW] is net scheduled grid import;
$P^{IT}_t$~[MW] is the exogenous IT load forecast
(Fig.~\ref{fig:itload}a); $P^{CLR}_t$~[MW] is the CLR curtailment
commitment submitted to SCED for hour $t$ (a scheduling reduction
in settled net import, not a claim about instantaneous physical
load); and $P^{ch}_t,P^{dis}_t$~[MW] are BESS charge/discharge
power in $[0, P^{max}]$, $P^{max}{=}10$~MW. At baseline
$c^{curtail}{=}0$, $P^{CLR}_t$ is always driven to its C6 ceiling,
so average CLR commitment equals the average of $P^{IT}_t{-}20$~MW
across the day, independent of price
(Section~\ref{sec:sensitivity}).

\textbf{C2 --- ESR mode exclusivity:}
\begin{equation}
P^{ch}_t \leq (1{-}\xi_t)P^{max}, \quad
P^{dis}_t \leq \xi_t P^{max}
\quad \forall t
\label{eq:c2}
\end{equation}
\noindent where $\xi_t \in \{0,1\}$ is a binary mode indicator
($\xi_t{=}1$ enables discharge, $\xi_t{=}0$ enables charge), the
ESR single-model exclusivity rule that a single inverter cannot
simultaneously charge and discharge~\cite{ercot_rtcb2025}. The LP
relaxation $\xi_t \in [0,1]$ returns integer solutions in practice
since mixed modes are strictly suboptimal here. Consequently,
Reg-Up capacity (a discharge-direction product under C5) is
squeezed toward zero whenever $\xi_t$ commits toward charge mode.

\subsection{SOC Dynamics}

\textbf{C3 --- SOC evolution (expected deployment):}
\begin{equation}
SOC_t = SOC_{t-1}
      + \eta^{ch}P^{ch}_t\Delta t
      - \frac{P^{dis}_t\Delta t}{\eta^{dis}}
      - \frac{\Delta t}{\eta^{dis}}
        \sum_{s\in\mathcal{S}_{e}}\bar{\beta}^s C^{s,\text{B}}_t
\label{eq:c3}
\end{equation}
\noindent where $SOC_t$~[MWh] is end-of-hour battery energy,
constrained to $[\underline{E}, \bar{E}]$ with
$\underline{E}{=}3$~MWh, $\bar{E}{=}28.5$~MWh (10\%/95\% of
rated); $\eta^{ch}{=}\eta^{dis}{=}0.95$. The final term subtracts
expected energy leakage through RRS, ECRS, and Non-Spin
deployments, weighted by $\bar{\beta}^s$ (Reg-Up excluded), with
$SOC_{init}{=}15$~MWh at $t{=}0$ so hour-0 decisions carry the
same SOC consequence as every other hour. C3 governs energy
accounting in expectation; worst-case physical feasibility is
enforced separately by C4.

\subsection{SOC Duration Stacking (Post-RTC+B Core Constraint)}
\label{sec:c4}

\textbf{C4 --- SOC duration stacking:}
\begin{equation}
SOC_t \;\geq\;
  \underbrace{\sum_{s \in \mathcal{S}_{h}} d^s C^{s,\text{B}}_t}_{\text{AS reservation}}
+ \underbrace{\frac{0.25\,P^{IT}_t}{\eta^{dis}}}_{\text{backup floor}}
\quad \forall t
\label{eq:c4}
\end{equation}
\noindent where $\mathcal{S}_h = \{\text{RRS, ECRS, Non-Spin}\}$;
$d^s$~[h] is the required SOC holding duration per product:
$d^{\text{RRS}}{=}0.5$~h, $d^{\text{ECRS}}{=}1.0$~h,
$d^{\text{Non-Spin}}{=}4.0$~h (Reg-Up/Dn are governed by power
headroom only and impose no SOC reservation). The AS reservation
$\sum_s d^s C^{s,\text{B}}_t$~[MWh] is the energy the BESS must
hold under simultaneous worst-case deployment of every committed
product, mirroring ERCOT's own DAM feasibility check. The backup
floor $0.25\,P^{IT}_t/\eta^{dis}$~[MWh] reserves 15~minutes of
ride-through at current IT load, consistent with Tier~III data
center reliability standards as adapted in~\cite{zhang2025}.

A 10~MW Non-Spin offer from the BESS alone would lock up
$4.0{\times}10{=}40$~MWh of SOC, exceeding the 30~MWh battery; the
CLR avoids this entirely, since load curtailment does not draw on
stored energy. This asymmetry drives the specialization in
Section~\ref{sec:results}, though C4 permits a narrow exception
rather than an absolute prohibition, detailed in
Section~\ref{sec:specialization}. C4 uses worst-case deployment to
check physical honorability of AS offers; C3 uses expected
deployment for realistic energy accounting.

\subsection{Remaining Constraints}

\textbf{C5 --- BESS power headroom:}
\begin{align}
P^{dis}_t + \textstyle\sum_{s\in\mathcal{S}_{dis}} C^{s,\text{B}}_t
  &\leq \xi_t P^{max}, \nonumber\\
P^{ch}_t + C^{\text{Reg-Dn,B}}_t &\leq (1{-}\xi_t)P^{max}
\label{eq:c5}
\end{align}
\noindent where $\mathcal{S}_{dis} = \{\text{Reg-Up, RRS, ECRS,
Non-Spin}\}$. Together the two inequalities cap discharge-side and
charge-side commitment at the 10~MW inverter rating in each mode.

\textbf{C6 --- CLR feasibility:}
\begin{equation}
P^{CLR}_t \leq P^{IT}_t - P^{IT,min}, \quad P^{IT,min}{=}20~\text{MW}
\label{eq:c6}
\end{equation}
\noindent where $P^{IT,min}$ is the minimum viable IT load to keep
latency-critical services running. At 35~MW nominal load this
leaves $\sim$15~MW of curtailment headroom on average, the
ceiling the optimizer saturates every hour at baseline.

\textbf{C7--C10 (bookkeeping).} The CLR offer is restricted to
ECRS and Non-Spin:
$C^{\text{Reg-Up,C}}_t{=}C^{\text{Reg-Dn,C}}_t{=}C^{\text{RRS,C}}_t{=}0$
$\forall t$ (C7). AS offers sum BESS and CLR contributions to the
awarded MW per product: $C^s_t{=}C^{s,\text{B}}_t{+}C^{s,\text{C}}_t$
$\forall s,t$ (C8). Daily SOC neutrality,
$SOC_{23}{=}SOC_0{=}0.5\,E^{rated}$, $E^{rated}{=}30$~MWh (C9),
prevents treating stored energy as a free subsidy across
independent daily runs. The cycling budget,
$\sum_t(P^{ch}_t{+}P^{dis}_t)\Delta t \leq 90$~MWh (C10), caps
daily throughput at 1.5 equivalent full cycles.

The MILP is implemented in Pyomo and solved with the open-source
HiGHS solver. A single day solves in under 0.5~s.

\section{Results and Discussion}
\label{sec:results}

\subsection{Representative Days: 15 July 2024 (Pre-) and 15 February 2026 (Post-RTC+B)}
\label{sec:repdays}

\begin{figure}[t]
  \centering
  \includegraphics[width=0.75\columnwidth]{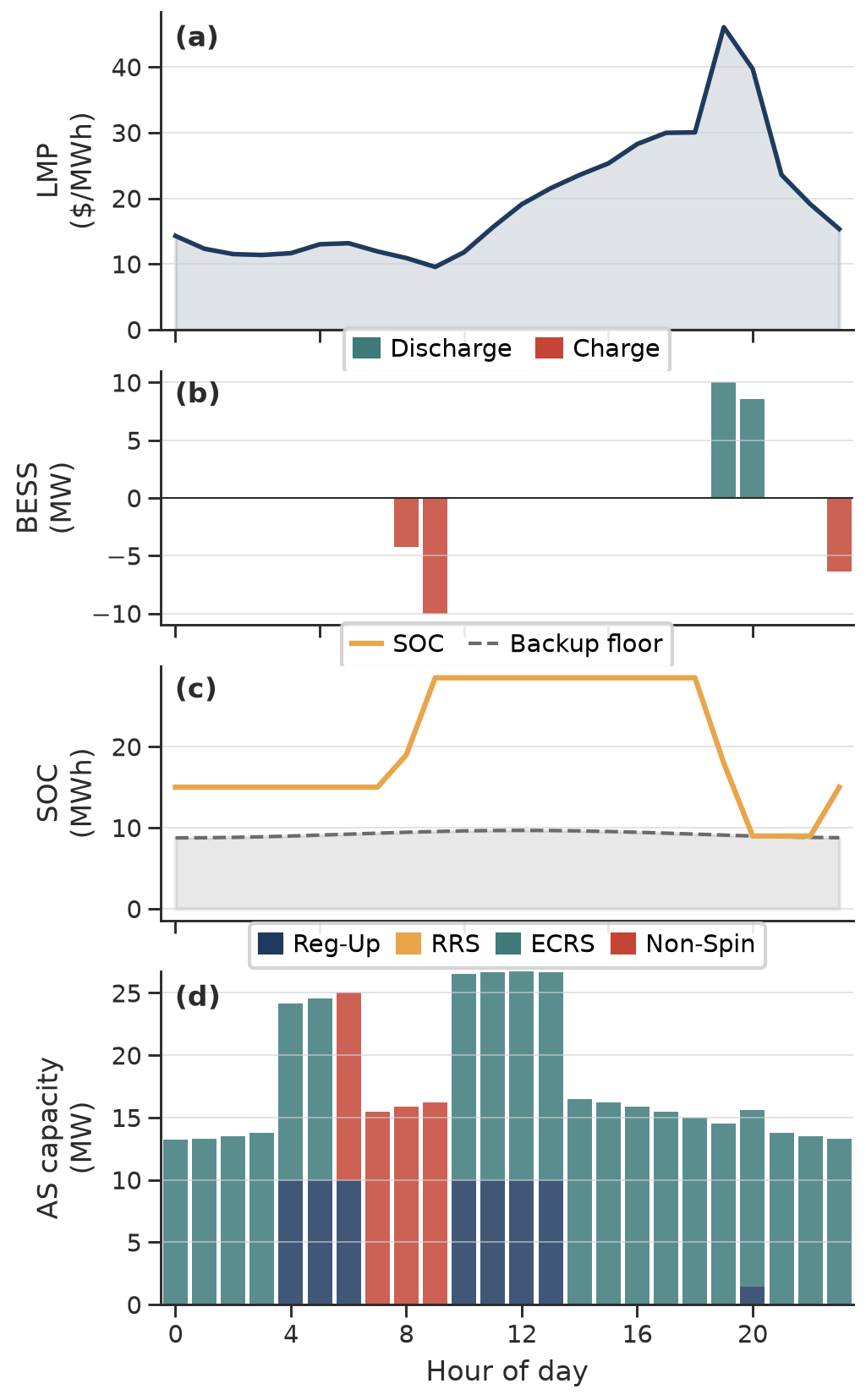}
  \caption{Scenario~F 24-hour dispatch, 15 July 2024 (pre-RTC+B).
  (a)~DAM energy LMP; (b)~BESS net power; (c)~SOC trajectory with
  embedded 15-min backup floor~\eqref{eq:c4}; (d)~stacked AS
  capacity offers by product.}
  \label{fig:dispatch}
\end{figure}

\begin{figure}[t]
  \centering
  \includegraphics[width=0.75\columnwidth]{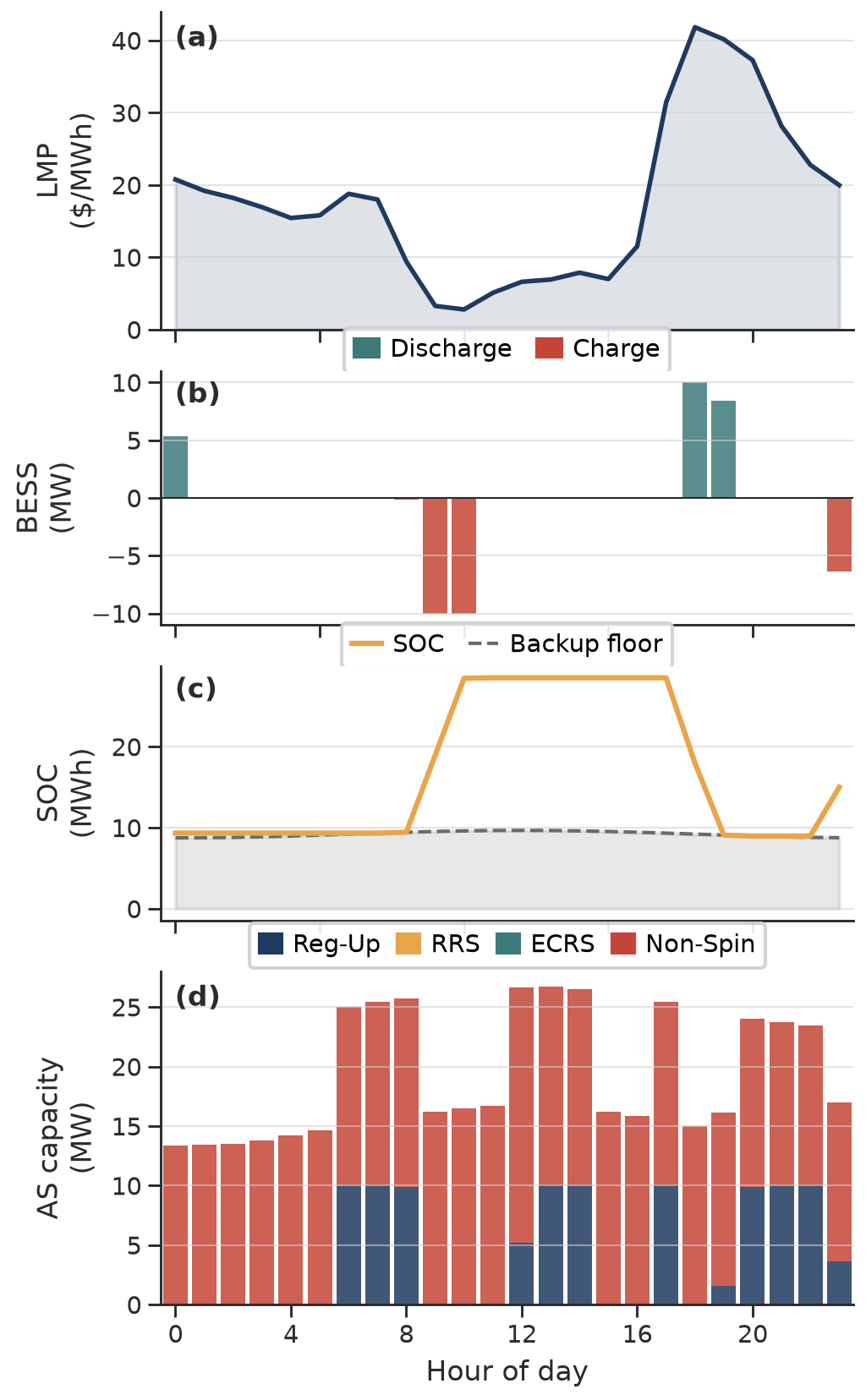}
  \caption{Scenario~F 24-hour dispatch, 15~February~2026
  (post-RTC+B). ECRS offers collapse to zero and Non-Spin via CLR
  dominates, per the mechanism in Section~\ref{sec:c4}.}
  \label{fig:dispatch_post}
\end{figure}

Figs.~\ref{fig:dispatch} and \ref{fig:dispatch_post} show Scenario~F
(full joint CLR+BESS participation) dispatch on each day.
Pre-RTC+B (15~Jul~2024) is a moderate day (LMP mean \$19.52/MWh,
range \$9.55--\$46.05) with a single afternoon-into-evening price
rise; post-RTC+B (15~Feb~2026) has a midday-valley shape
(\$20.77/MWh at hour~0, \$2.79 at hour~10, \$41.83 at hour~18).

On both days the BESS charges at the two lowest-price hours and
discharges at the two highest, plus a smaller charge near hour~23
on each day (6.34~MW) that restores the C9 daily SOC target rather
than responding to price. SOC rises to the 28.5~MWh ceiling and
holds there until the price peak, then falls to exactly
8.978947~MWh by hour~20 on \emph{both} days, matching the C4
backup floor to six significant figures, since $P^{IT}_{20}$ is
identical by construction and the AS reservation term is zero at
that hour in both regimes. This confirms C4, not price, sets the
floor of the discharge.

Table~\ref{tab:scenarios} compares three scenarios: passive (P, no
BESS/CLR), energy-only BESS (E, arbitrage only), and full joint
participation (F). Moving P to F cuts net daily cost 55.9\%
pre-RTC+B and 54.3\% post-RTC+B, nearly identical despite very
different AS price environments, driven in both cases by the CLR
commitment entering C1, which dominates over AS revenue and
arbitrage. Degradation cost is 11.05\% of gross revenue pre-RTC+B
and 18.65\% post-RTC+B: with ECRS no longer competing for SOC
post-RTC+B, the battery cycles more freely (throughput 50.55~MWh
vs.\ 39.09~MWh), raising degradation's share of revenue. BESS
arbitrage in F sits within \$1--2 of E on both days, confirming
the SOC reservation in~\eqref{eq:c4} costs almost nothing in
arbitrage volume.

\begin{table}[t]
\caption{Scenario Comparison, Both Representative Days}
\label{tab:scenarios}
\centering
\scriptsize
\begin{tabular}{lrr}
\toprule
Metric & \textbf{Pre (15 Jul '24)} & \textbf{Post (15 Feb '26)} \\
\midrule
Net cost --- P (\$)         & $16{,}411$ & $14{,}695$ \\
Net cost --- E (\$)         & $15{,}484$ & $13{,}579$ \\
Net cost --- F (\$)         & $7{,}236$  & $6{,}721$  \\
AS capacity revenue (\$)    & $1{,}207$  & $671$      \\
Energy arbitrage (\$)       & $561$      & $683$      \\
Grid energy cost (\$)       & $8{,}809$  & $7{,}823$  \\
Avg.\ CLR commit (MW)       & 15.0       & 15.0       \\
Avg.\ ECRS offer (MW)       & 12.39      & 0.00 \\
Avg.\ Non-Spin offer (MW)   & 2.61       & 15.21      \\
BESS throughput F (MWh)     & 39.09      & 50.55      \\
\bottomrule
\end{tabular}
\end{table}

One caveat: the representative-day LMPs (\$19.52 pre, \$17.72
post) run opposite the 590-day aggregate (\$27.10 vs.\ \$34.26,
Section~\ref{sec:regime}) --- single-day noise, not the aggregate
finding.

\subsection{Revenue Structure}

Net daily cost improves monotonically P$\to$E$\to$F in both
regimes: E improves on P through arbitrage alone; F improves
further since the CLR opens a revenue stream that does not compete
with the BESS for SOC (C4 governs BESS AS eligibility, C6 alone
governs CLR curtailment).

\subsection{BESS--CLR Product Specialization}
\label{sec:specialization}

\begin{figure}[t]
  \centering
  \includegraphics[width=\columnwidth]{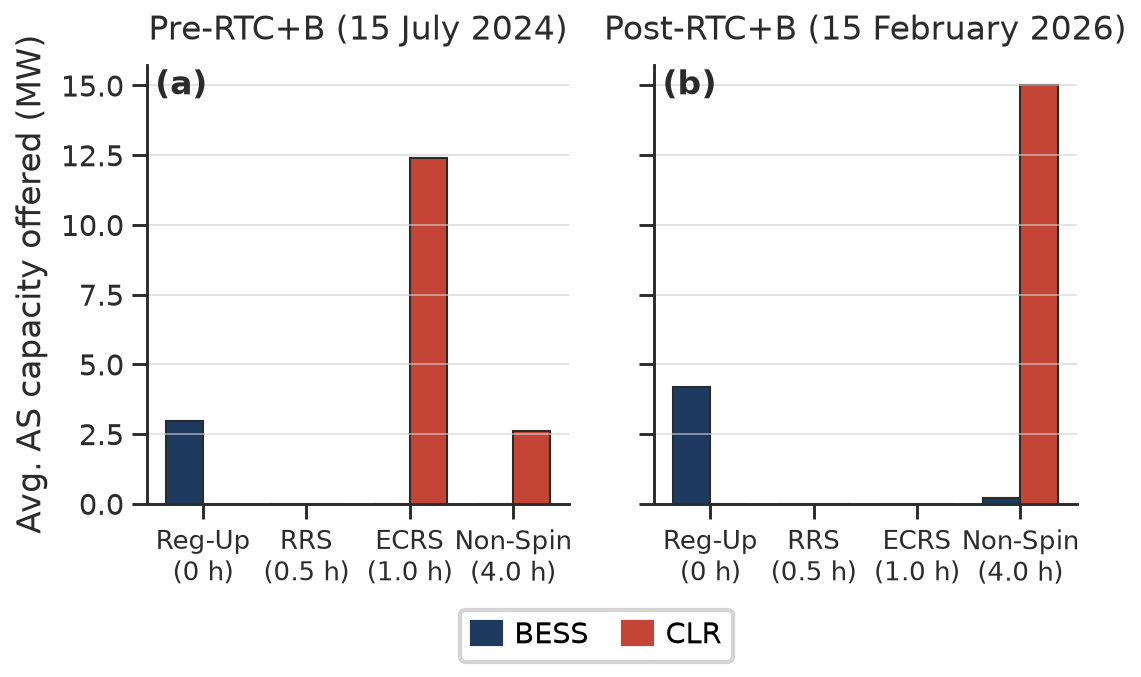}
  \caption{Average AS capacity offered by BESS and CLR per
  product, pre-RTC+B (left) and post-RTC+B (right); SOC duration
  requirements shown in parentheses.}
  \label{fig:spec}
\end{figure}

Fig.~\ref{fig:spec} shows average AS capacity by asset and
product. Pre-RTC+B, the BESS offers 2.98~MW of Reg-Up on average
and zero of every other product; the CLR offers 12.39~MW of ECRS
and 2.61~MW of Non-Spin, 100\% of both totals whenever nonzero.

Post-RTC+B, the pattern holds with one dominant exception plus
four minor ones. BESS Non-Spin is zero in 19 of 24 hours; the
CLR's own share sits at the 15.0~MW C6 ceiling every hour, so the
total Non-Spin offer averages 15.21~MW. At hour~12 the BESS
commits 4.71~MW of Non-Spin plus 5.19~MW of Reg-Up simultaneously
--- an order of magnitude above the four other nonzero hours (each
under 0.15~MW) --- pressing the 10~MW inverter cap under C5. Two
conditions coincide: SOC sits at its 28.5~MWh ceiling, so C4's
slack is unusually large, and that hour's Non-Spin MCPC
(\$0.93/MW-h) exceeds ECRS (\$0.37/MW-h), reversing their usual
order; C4 behaves as a continuous shadow price on SOC, not a
binary gate. Averaged over the day, BESS Non-Spin is 0.214~MW and
BESS ECRS is exactly zero, so the CLR still carries the
overwhelming majority of long-duration AS capacity.

This specialization emerges from C4
interacting with a 30~MWh battery's hard energy limit versus a
curtailable load's lack of one, a structural complementarity
between the BESS (short-duration, power-headroom products under
C5) and the CLR (long-duration products under C6/C7, which do not
consume SOC), absent from prior formulations.

\subsection{Multi-Day Regime Comparison}
\label{sec:regime}

\begin{figure}[t]
  \centering
  \includegraphics[width=\columnwidth]{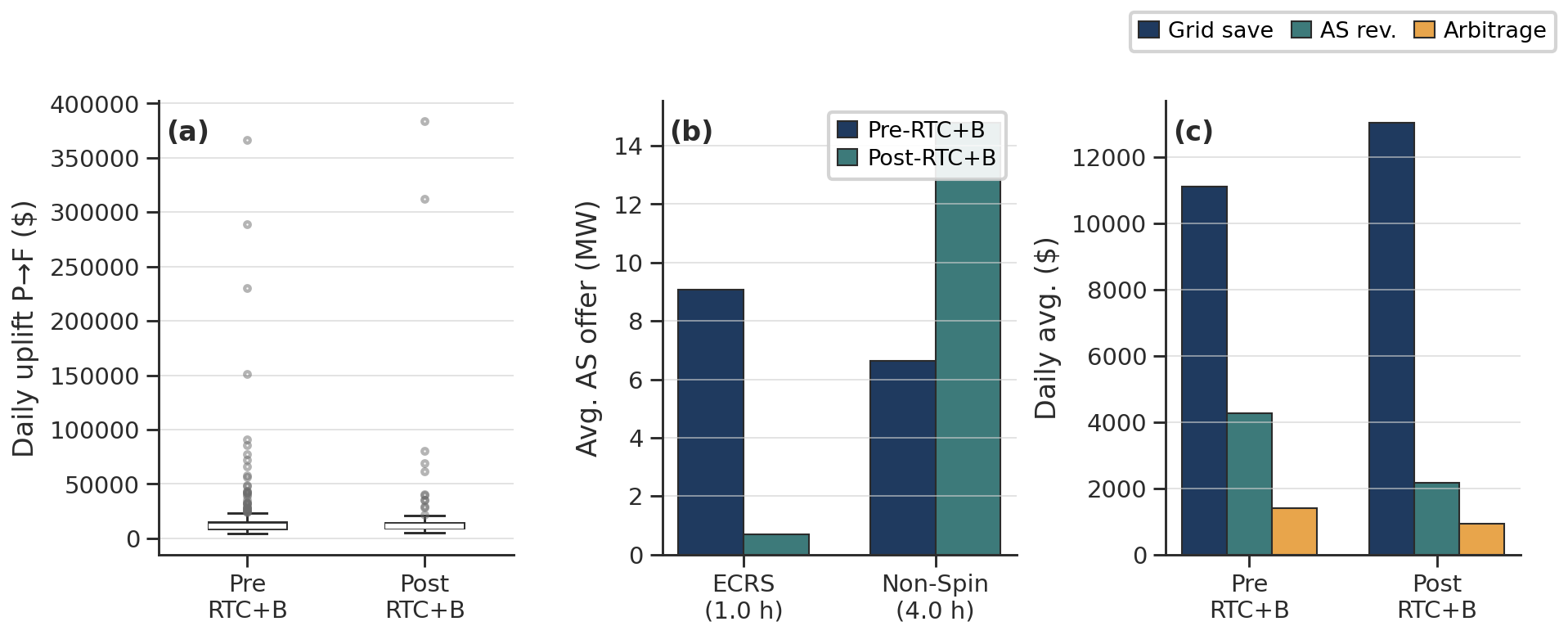}
  \caption{Pre- vs.\ post-RTC+B comparison (364/226 days).
  (a)~Daily uplift P$\to$F distribution; (b)~ECRS/Non-Spin average
  offers shift as ECRS prices collapse; (c)~uplift composition:
  grid savings rise, AS revenue and arbitrage fall.}
  \label{fig:regime}
\end{figure}

Table~\ref{tab:regime} reports aggregate statistics across 590
simulation days (364 pre-RTC+B, 226 post-RTC+B), and
Fig.~\ref{fig:regime} visualizes the regime shift.

\begin{table}[t]
\caption{Multi-Day Statistics: Pre- vs.\ Post-RTC+B}
\label{tab:regime}
\centering
\scriptsize
\begin{tabular}{lrr}
\toprule
Metric & \textbf{Pre} & \textbf{Post} \\
       & \textbf{364 days} & \textbf{226 days} \\
\midrule
Mean daily uplift P$\to$F (\$)    & $16{,}553$  & $15{,}901$ \\
Median daily uplift (\$)          & $10{,}995$  & $11{,}155$ \\
10th--90th percentile range (\$)  & $7{,}010$--$22{,}620$ & $7{,}817$--$17{,}671$ \\
Mean AS capacity revenue (\$)     & $4{,}270$   & $2{,}168$  \\
Mean grid cost saving (\$)        & $11{,}116$  & $13{,}045$ \\
Mean energy arbitrage (\$)        & $1{,}395$   & $933$      \\
Avg.\ ECRS offer (MW)             & 9.07        & 0.69 \\
Avg.\ Non-Spin offer (MW)         & 6.63        & 14.80 \\
Avg.\ Reg-Up offer (MW)           & 4.65        & 3.42 \\
Mean LMP (\$/MWh)                 & 27.10       & 34.26 \\
Mean ECRS MCPC (\$/MW-h)          & 8.25        & 2.15 \\
\bottomrule
\end{tabular}
\end{table}

The headline number is mean daily uplift moving from P to F:
\$16{,}553 pre-RTC+B versus \$15{,}901 post-RTC+B, a difference of
\$652 (3.9\%). Three channels drive this shift. AS revenue falls
49.2\% ($-$\$2{,}102/day), driven by the ECRS MCPC collapse, while
grid cost savings rise 17.4\% ($+$\$1{,}929/day), since post-RTC+B
LMP is 26.4\% higher and each MW of CLR curtailment through C1
displaces costlier grid energy. Together these two nearly, but do
not fully, cancel, netting a \$173/day loss on their own. The third
channel, energy arbitrage, then compounds it: arbitrage falls
33.1\% ($-$\$462/day) as the narrower post-RTC+B intraday spread
leaves less value for the BESS, and a marginal rise in degradation
cost (\$5/day) adds a final touch, together reproducing the
observed \$652/day decline. These figures assume zero curtailment
cost (Section~\ref{sec:assumptions}); Section~\ref{sec:sensitivity}
shows the gain stays positive but falls substantially at a
realistic cost. Because ERCOT's daily prices cluster around
scarcity events rather than independent draws, we characterize
this gap through its distributional summaries
(Table~\ref{tab:regime}, Fig.~\ref{fig:regime}) rather than a
single significance test.

The AS-revenue collapse is a mechanical consequence of RTC+B's
design, structurally compressing AS clearing prices via the new
co-optimized Demand Curve, irrespective of season; the LMP rise,
which RTC+B does not directly target, more plausibly reflects
concurrent load growth. Restricting both samples to the identical
Jan~1--Jul~19 window one and two years apart (n=200 pre, n=199
post) leaves the AS-MCPC gap larger, not smaller (\$6.10 to
\$9.66/MW-h), and the LMP gap of
comparable magnitude (\$7.16 to \$6.76/MWh), evidence against the
pre/post difference being primarily seasonal.

The mean-to-median gap reflects ERCOT's scarcity-day asymmetry: a
few high-LMP days pull the mean above the median (pre-RTC+B
90th-percentile uplift \$22{,}620 vs.\ median \$10{,}995); the
median suits investment planning, the mean revenue forecasting.
The ECRS offer drop (9.07 to 0.69~MW) reflects reallocation toward
Reg-Up (which reserves none under C4), not a now-marginal product;
the Non-Spin increase (6.63 to 14.80~MW) is bounded by the CLR's
C6 headroom of $\sim$15~MW.

\subsection{Sensitivity to the CLR Curtailment-Cost Assumption}
\label{sec:sensitivity}

The results above assume $c^{curtail}{=}0$
(Section~\ref{sec:assumptions}), under which C1 and C6 drive
$P^{CLR}_t$ to its ceiling whenever $\lambda^E_t{>}0$.
Table~\ref{tab:sensitivity} re-solves the full 590-day panel at
$c^{curtail} \in \{0,10,25,50,100,200\}$~\$/MWh: CLR commitment
holds near its 15~MW ceiling through $\sim$\$10/MWh, falls sharply
between \$10 and \$50/MWh, then settles toward a small residual
rather than reaching zero, with grid-cost savings and uplift
tracking the same shape in both regimes. This confirms where the
paper's largest revenue channel depends on the curtailment-cost
assumption, while showing the BESS--CLR specialization (governed
by C4, not C6) is structurally robust to it.

\begin{table}[t]
\caption{Curtailment-Cost Sensitivity, Both Regimes (Scenario F)}
\label{tab:sensitivity}
\centering
\scriptsize
\begin{tabular}{lrrrrrr}
\toprule
& \multicolumn{2}{c}{Avg.\ CLR (MW)} & \multicolumn{2}{c}{Grid saving (\$)} & \multicolumn{2}{c}{Uplift (\$)} \\
$c^{curtail}$ & Pre & Post & Pre & Post & Pre & Post \\
\midrule
0   & 15.00 & 14.88 & 11{,}116 & 13{,}045 & 16{,}553 & 15{,}901 \\
10  & 13.75 & 13.78 & 10{,}937 & 12{,}944 & 13{,}042 & 12{,}466 \\
25  & 5.19  & 7.72  & 7{,}663  & 10{,}289 & 9{,}669  & 8{,}313  \\
50  & 1.64  & 1.85  & 5{,}199  & 5{,}944  & 7{,}946  & 5{,}993  \\
100 & 0.56  & 0.40  & 3{,}929  & 4{,}086  & 6{,}826  & 5{,}039  \\
200 & 0.22  & 0.18  & 3{,}205  & 3{,}461  & 5{,}999  & 4{,}419  \\
\bottomrule
\end{tabular}
\end{table}

\section{Conclusion and Future Work}

This paper formulated a MILP for a co-located DC+BESS in ERCOT,
jointly registered as CLR+ESR, with explicit SOC duration stacking
under post-RTC+B rules, validated on 590 real ERCOT DAM days.
First, C4 produces a spontaneous BESS--CLR product specialization:
the BESS concentrates on short-duration products while the CLR
carries Non-Spin, which the BESS offers materially only when SOC
sits at its ceiling with no competing draw --- one dominant hour
of 48 examined. Second, grid cost
reduction through CLR curtailment via C1 is the dominant revenue
mechanism in both regimes, not AS capacity payments, though this
is contingent on the $c^{curtail}{=}0$ assumption quantified in
Section~\ref{sec:sensitivity}. Third, mean daily uplift falls only
3.9\% despite a 49.2\% decline in AS revenue, since a 17.4\% rise
in grid-cost savings nearly, but not fully, offsets it; both the
post-RTC+B sample's seasonal composition and the curtailment-cost
assumption are examined further via the robustness checks in
Sections~\ref{sec:regime} and~\ref{sec:sensitivity}, though a
fully season-matched multi-year panel remains future work.

\section*{Acknowledgment}

The authors used Claude (Anthropic) for grammar correction, language refinement, readability enhancement, and assistance in code scripting and debugging. The AI tool was not used in the formulation of the problem, development of the methodology, technical analysis, or the conclusions presented in this article.


\begin{thebibliography}{00}
\scriptsize
\setlength{\itemsep}{0pt}\setlength{\parskip}{0pt}\setlength{\parsep}{0pt}

\bibitem{zhang2025}
Y.~Zhang, H.~Tang, H.~Li, and S.~Wang,
``Unlocking the flexibilities of data centers for smart grid
services: Optimal dispatch and design of energy storage systems
under progressive loading,''
\textit{Energy}, vol.~316, p.~134511, 2025.

\bibitem{fu2020}
Y.~Fu, X.~Han, K.~Baker, and W.~Zuo,
``Assessments of data centers for provision of frequency
regulation,''
\textit{Applied Energy}, vol.~277, p.~115621, 2020.

\bibitem{shi2016}
Y.~Shi, B.~Xu, B.~Zhang, and D.~Wang,
``Leveraging energy storage to optimize data center electricity
cost in emerging power markets,''
in \textit{Proc.\ ACM Int.\ Conf.\ Future Energy Systems
(e-Energy)}, Waterloo, ON, Canada, 2016.

\bibitem{iqbal2026}
H.~Iqbal and A.~Sarwat,
``Risk-aware data center BESS dispatch with MILP, machine learning,
and stochastic outage simulations,''
\textit{IEEE Access}, vol.~14, pp.~60593--60615, 2026.

\bibitem{sparks2025}
R.~Sparks, S.~Tobias, T.~Kemabonta, J.~Nelson, and N.~Johnson,
``Microgrid system sizing and aggregation of distributed energy
resources for wholesale market participation,''
\textit{Applied Energy}, vol.~400, art.\ 126537, 2025.

\bibitem{xu2016}
B.~Xu, Y.~Dvorkin, D.~Kirschen, C.~A.~Silva-Monroy,
and J.-P.~Watson,
``A comparison of policies on the participation of storage
in U.S.\ frequency regulation markets,''
in \textit{Proc.\ IEEE Power \& Energy Society General Meeting},
2016.

\bibitem{comello2019}
S.~Comello and S.~Reichelstein,
``The emergence of cost effective battery storage,''
\textit{Nature Communications}, vol.~10, art.\ 2038, 2019.

\bibitem{shehabi2024}
A.~Shehabi, S.~J.~Smith, A.~Hubbard, A.~Newkirk, N.~Lei,
M.~A.~B.~Siddik, B.~Holecek, J.~Koomey, E.~Masanet, and
D.~Sartor,
``2024 United States data center energy usage report,''
Lawrence Berkeley National Laboratory, Berkeley, CA, USA,
LBNL-2001637, 2024.

\bibitem{ercot_rtcb2025}
Electric Reliability Council of Texas (ERCOT),
``ERCOT goes live with Real-Time Co-optimization plus Batteries
(RTC+B),'' news release, Dec.\ 5, 2025. [Online]. Available:
https://www.ercot.com/news/release/12052025-ercot-goes-live

\bibitem{ercot_lr_training2025}
Electric Reliability Council of Texas (ERCOT), A.~Pataray,
``Load resource overview and changes introduced with the
Real-Time Co-Optimization,'' ERCOT Demand Integration training
presentation, June~9, 2025.

\bibitem{he2021}
G.~He, S.~Kar, J.~Mohammadi, P.~Moutis, and J.~F.~Whitacre,
``Power system dispatch with marginal degradation cost of battery
storage,'' \textit{IEEE Transactions on Power Systems}, vol.~36,
no.~4, pp.~3552--3562, 2021.

\bibitem{utilitydive2026}
R.~Walton,
``ERCOT's large load queue jumped almost 300\% last year,''
\textit{Utility Dive}, Jan.\ 6, 2026. [Online]. Available:
https://www.utilitydive.com/news/ercots-large-load-queue-jumped-almost-300-last-year-official/808820/

\end{thebibliography}
\end{document}